\PassOptionsToPackage{super,comma,sort&compress}{natbib}
\documentclass[english,prl,preprint,10pt,nofootinbib,twocolumn]{revtex4-2} 

\setcitestyle{super}
\usepackage{amsmath}
\usepackage{amssymb}
\usepackage{wasysym}
\usepackage{graphicx}
\usepackage{babel}
\usepackage{multirow}
\usepackage{array}
\usepackage{verbatim}
\usepackage[colorlinks=true, pdfstartview=FitV, linkcolor=blue, citecolor=blue, urlcolor=blue]{hyperref} 
\usepackage{xcolor}
\usepackage{bm}
\usepackage{lineno} 

\addto\captionsenglish{}

\def\eg       {{\it e.g.}}

\newcommand{\mr}[1]{\mathrm{#1}}
\newcommand{\unit}[1]{\,\mathrm{#1}}
\newcommand{\um}{\,\mu{\rm m}}
\newcommand{\us}{\,\mu{\rm s}}
\newcommand{\uA}{\,\mu{\rm A}}
\newcommand{\uT}{\,\mu{\rm T}}
\newcommand{\nUnit}{\times10^{12}~\mr{cm}^{-2}}

\newcommand{\degree}{^\circ}

\newcommand{\Bext}{B_\mr{ext}}

\newcommand{\BzP}{B_z^{(+)}}
\newcommand{\BzM}{B_z^{(-)}}
\newcommand{\BzPM}{B_z^{(\pm)}}
\newcommand{\BzNR}{B^{(\mr{nr})}_z}

\newcommand{\bzP}{b^{(+)}_z}
\newcommand{\bzM}{b^{(-)}_z}
\newcommand{\bzPM}{b^{(\pm)}_z}
\newcommand{\bzNR}{b^{(\mr{nr})}_z}
\newcommand{\bzNRint}{K_\mr{P}}

\newcommand{\IP}{I^{(+)}}
\newcommand{\IM}{I^{(-)}}
\newcommand{\IPM}{I^{(\pm)}}

\newcommand{\J}{\bm{\mr{J}}}
\newcommand{\JmP}{J^{(+)}}
\newcommand{\JmM}{J^{(-)}}
\newcommand{\JmPM}{J^{(\pm)}}

\newcommand{\jmNR}{j^{(\mr{nr})}}

\newcommand{\bNL}{\beta}
\newcommand{\Dv}{D_\nu}
\newcommand{\Dh}{D_\mr{H}}
\newcommand{\EF}{\varepsilon_\mr{F}}
\newcommand{\fNL}{f_\mr{nl}}
\newcommand{\kF}{k_\mr{F}}
\newcommand{\Lc}{L_\mr{c}}
\newcommand{\lee}{l_\mr{ee}}
\newcommand{\lmr}{l_\mr{mr}}
\newcommand{\mast}{m^\ast}

\newcommand{\Remr}{\mr{Re_{mr}}}
\newcommand{\Rev}{\mr{Re}}

\newcommand{\SNR}{S_{\mr{nr}}}
\newcommand{\tmr}{\tau_\mr{mr}}
\newcommand{\uV}{\bm{\mr{u}}}
\newcommand{\Vbg}{V_\mr{BG}}
\newcommand{\VbgCNP}{V^\mr{CNP}_\mr{BG}}
\newcommand{\Vsd}{V_\mr{SD}}
\newcommand{\vF}{v_\mr{F}}
\newcommand{\zv}{\bm{\hat{\mr{z}}}}

\newcommand{\nablaV}{\bm{\nabla}}
\newcommand{\nuH}{\nu_\mr{H}}

\newcommand{\wc}{\omega_\mr{c}}

\PassOptionsToPackage{normalem}{ulem}

\begin{document}

\title{Direct observation of nonlinear hydrodynamic electron flow in graphene}
\author{Chaoxin~Ding$^{1,2,*}$, Jorge~Estrada-Álvarez$^{3}$, Maya~Klang$^{1,2}$, Debang~Shi$^{1,2}$, Sofie~Kölling$^{1,2}$, Takashi~Taniguchi$^4$, Kenji~Watanabe$^5$, Christian~L.~Degen$^{1,2,*}$}
\affiliation{$^1$Department of Physics, ETH Z\"urich, Otto Stern Weg 1, 8093 Z\"urich, Switzerland.}
\affiliation{$^2$Quantum Center, ETH Z\"urich, 8093 Z\"urich, Switzerland.}
\affiliation{$^3$GISC, Departamento de Física de Materiales, Universidad Complutense, Madrid, Spain}
\affiliation{$^4$Research Center for Materials Nanoarchitectonics, National Institute for Materials Science, 1-1 Namiki, Tsukuba 305-0044, Japan.}
\affiliation{$^5$Research Center for Electronic and Optical Materials, National Institute for Materials Science, 1-1 Namiki, Tsukuba 305-0044, Japan.}

{\renewcommand{\thefootnote}{*}%
	\footnotetext{Email: chding@phys.ethz.ch, degenc@ethz.ch.}}


\maketitle

\textbf{
	Hydrodynamics provides a universal framework for describing the collective behavior of interacting many-body systems~\cite{landau1987fluid,alfven1942existence,lebek2025navier,monaghan2012smoothed,marchetti2013hydrodynamics}, while its inherent nonlinearity presents long-standing challenges~\cite{carlson2023millennium,castelvecchiopenai}. In recent years, solid-state systems have emerged as a promising platform for exploring hydrodynamics~\cite{bandurin2016, huang2024graphite, xue2026magnon}. Specifically, interacting electrons can exhibit Poiseuille flow~\cite{sulpizio2019, ku2020} and current vortices~\cite{aharon2022, palm2024} that are characteristics of viscous fluids in the linear regime~\cite{polini2020viscous}.
	Here, we report direct observation of nonlinear electron hydrodynamics at room temperature. Using a scanning single-spin magnetometer, we image the non-reciprocal electron flow through a graphene constriction, serving as an experimental hallmark for the nonlinear convection term in the Navier-Stokes equation. We demonstrate that the direction of non-reciprocal current flow is determined by the sign of charge carriers and opposite for electrons and holes. Finally, by imaging magnetotransport~\cite{ding2026direct}, we observe a non-reciprocal transverse deflection of the charged fluid that escapes classical hydrodynamics and requires introducing a hitherto unrecognized Hall convection term into the Navier-Stokes equation. Our results highlight the potential of local imaging techniques for revealing emergent electronic transport phenomena and open new possibilities to explore unconventional nonlinear hydrodynamics in condensed matter.
}
\\

Derived from Newton's second law, the Navier–Stokes equation stands as a cornerstone of classical physics, capturing fluid phenomena across a wide range of systems including classical liquids, plasmas, and quantum gases~\cite{landau1987fluid, alfven1942existence, lebek2025navier}. This canonical formulation of hydrodynamics, which describes interacting microscopic systems based on conservation laws, has been extensively used across science and engineering~\cite{monaghan2012smoothed,marchetti2013hydrodynamics}. 
Despite the broad applicability of the Navier-Stokes equation, its complete solution poses a fundamental mathematical challenge~\cite{carlson2023millennium,castelvecchiopenai}.  At the heart of its complexity lies the inherent nonlinearity of the fluid flow $\uV$, described by the convective acceleration $(\uV\cdot\bm{\nabla})\uV$.  Well-known consequences of this term are vortex shedding and turbulence~\cite{pope2000turbulent}.  Even well before the onset of turbulence, however, the convective term can already generate signatures beyond linear hydrodynamics, such as non-reciprocal flow that displays different spatial profiles for opposite driving directions~\cite{nguyen2021early}.

Over the past years, the study of hydrodynamics has been extended to solid-state systems~\cite{gurzhi1968} where internal collisions between electrons~\cite{de1995hydrodynamic, vool2021, aharon2022}, magnons~\cite{xue2026magnon} or phonons~\cite{huang2024graphite} establish local equilibrium leading to fluid-like transport.
In particular, strongly interacting electrons were found to exhibit conductance~\cite{bandurin2016,krishnakumar2017,ginzburg2021,estrada2025superballistic} and spatial transport~\cite{sulpizio2019, ku2020, jenkins2022, palm2024, zhang2026imaging} signatures that provided direct evidence for linear viscous electron fluids~\cite{polini2020viscous}.
Considerable effort has recently been devoted to extending experiments to the nonlinear regime~\cite{geurs2020,geurs2025supersonic,zhang2026imaging, monari2026electron}.
However, unambiguous assignment of observed transport signatures to nonlinear hydrodynamics has remained challenging.

In this work, we report direct evidence of nonlinear hydrodynamic transport in an electron fluid. Using a scanning nitrogen-vacancy (NV) magnetometer, we image non-reciprocal current flow in graphene at room temperature (Fig.~\ref{fig:fig1}\textbf{a}). We demonstrate that the direction of convective acceleration is opposite for electron and hole carriers, thereby distinguishing the charge polarity without the need of an external magnetic field. Further, we find that charged fluids in a magnetic field exhibit a convective deflection that has no counterpart in classical hydrodynamics.

\subsection{Nonlinear electron hydrodynamics and current non-reciprocity}

In conductors where the electron-electron scattering dominates, the electron flow becomes hydrodynamic. The associated drift velocity $\uV$ can then be modeled by the Navier-Stokes-Ohm equation~\cite{narozhny2022hydrodynamic,estrada2024alternative,hui2025hydrodynamics, supplementary}, which for incompressible fluids in the steady state is given by
\begin{widetext}
	\begin{equation}\label{eqn:nonlinear hydro u}
		(\uV\cdot\nablaV)\uV-\nu\nablaV^2\uV+\frac{\uV}{\tmr}
		+ \wc\uV\times\zv + \nuH\nablaV^2(\uV\times\zv)
		= \frac{q}{m^\star}(-\nablaV\Phi) \ .
	\end{equation}
\end{widetext}
Here, $(\uV\cdot\bm{\nabla})\uV$ is the convective acceleration, $\nu\bm{\nabla}^2\uV$ is the viscous force term, $\uV/\tmr$ is the ohmic dissipation, $\wc\uV\times\zv$ is the Lorentz deflection, $\nuH\nablaV^2(\uV\times\zv)$ is the Hall viscosity, and $\bm{\nabla}\Phi$ is the electric potential gradient.  Further, $\nu$ and $\nuH$ are the kinematic and Hall viscosities, $\tmr$ the momentum relaxation time, $\wc$ the cyclotron frequency, $\mast$ the cyclotron mass, and $q$ the carrier charge ($-e$ for electrons and $+e$ for holes).
For current flow in the single-carrier regime, equation~\eqref{eqn:nonlinear hydro u} can be written in terms of the current density $\J = |n|q\uV$ (Methods), where $n$ is the carrier density. 

Notably, the convective acceleration $(\uV\cdot\bm{\nabla})\uV$ is the only nonlinear term in equation~\eqref{eqn:nonlinear hydro u}; its strength relative to the viscous term and the ohmic term is given by two Reynolds numbers~\cite{hui2021beyond, hui2025hydrodynamics},
\begin{eqnarray}
	\Rev = \frac{u}{\vF}\frac{4\Lc}{\lee} \quad \text{and} \quad
	\Remr = \frac{u}{\vF}\frac{\lmr}{\Lc} \ , 
\end{eqnarray}
respectively, where $u=|\uV|$, $\vF$ is the Fermi velocity, $\Lc$ is the characteristic length of the flow geometry, $\lee=4\nu/\vF$ and $\lmr=\vF\tmr$ are the electron-electron and momentum-relaxing scattering lengths, respectively.  For nonlinear effects to become relevant, both Reynolds numbers need to be sufficiently large ($\gtrsim 10^{-1}$), but they scale oppositely with $\Lc$.
The optimum, corresponding to $\Rev=\Remr= 2u/\vF\sqrt{\lmr/\lee}$, is reached when $\Lc$ equals the Gurzhi length, $\Dv=\sqrt{\lee\lmr/4}$~\cite{bandurin2016,polini2020viscous,varnavides2023charge}.  Most existing studies of electron hydrodynamics operated at Reynolds numbers $\lesssim 10^{-2}$ that were far from the nonlinear regime~\cite{bandurin2016,krishnakumar2017,ginzburg2021, estrada2025superballistic,sulpizio2019, ku2020, palm2024,hui2025hydrodynamics}.

\begin{figure*}[h]
	\centering
	\includegraphics[width=0.88\textwidth]{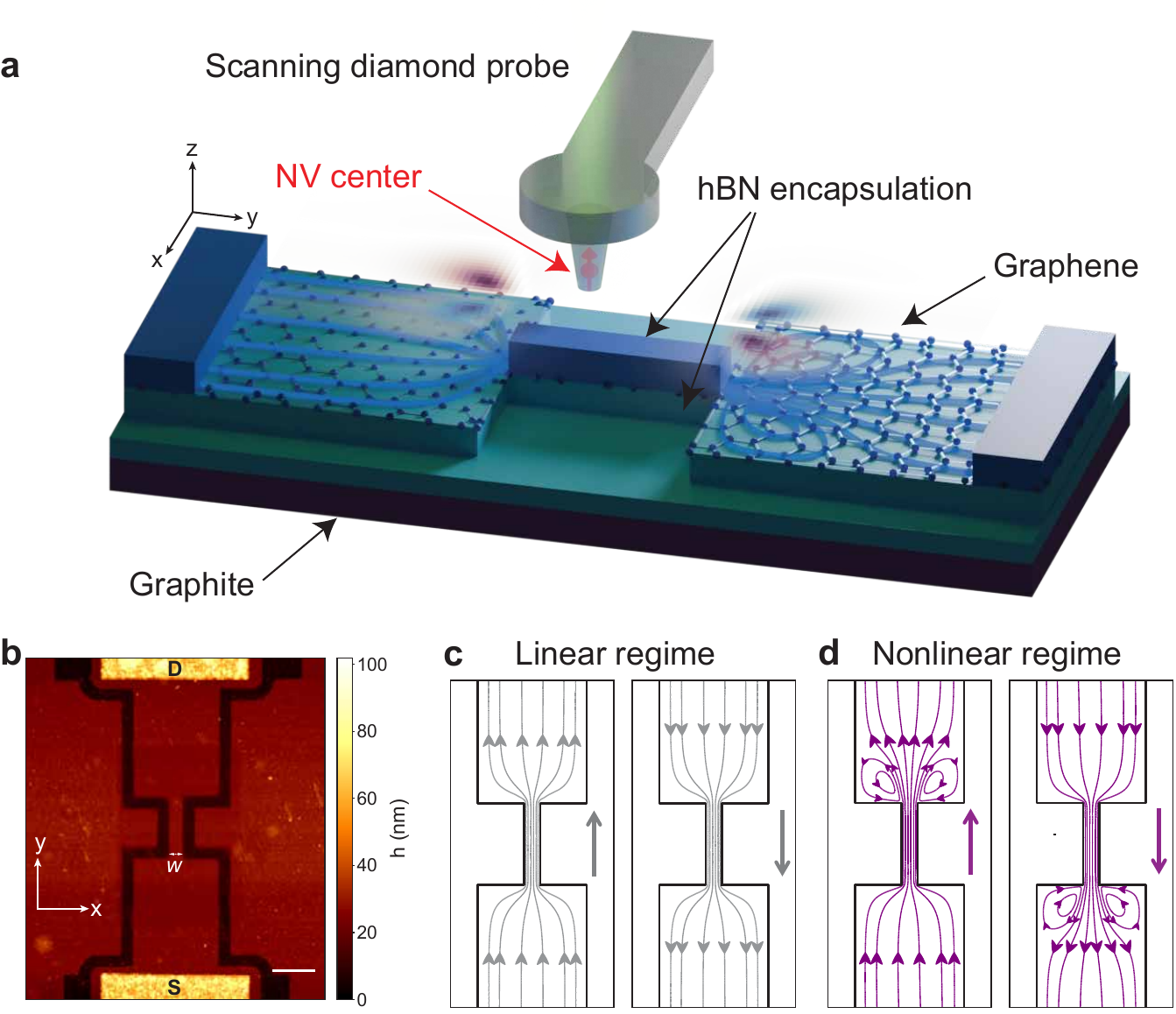} 
	\caption{
		{\bf Probing nonlinear hydrodynamics by imaging non-reciprocal current flow.}
		{\bf a,} Schematic of the experimental setup, consisting of a scanning nitrogen-vacancy (NV) magnetometer and an hexagonal-boron-nitride (hBN)-encapsulated monolayer graphene device with a graphite backgate. The diamond scanning probe contains near its apex a single NV center as a magnetic field sensor and is scanned at $z \sim 110\unit{nm}$ above the graphene layer.
		{\bf b,} Topography of the graphene device consisting of a wide channel with a narrow constriction (width $w=0.3\unit{\um}$). Bright features located on the top and bottom are gold contacts. In the default contact configuration, the top contact (D) is connected to the drain such that a positive source-drain bias induces upward current flow. Scale bar, $1\unit{\um}$.
		{\bf c,} Flow of charge carriers in the linear regime. Reversing the current direction reverses the flow without changing its profile.
		{\bf d,} In the nonlinear regime, the profiles for opposite flow directions differ. Specifically, the flow ejected from the constriction behaves like a concentrated jet with vortices forming on the two edges.
	}
	\label{fig:fig1}
\end{figure*}

To probe nonlinear hydrodynamics, we fabricate the graphene constriction device shown in Fig.~\ref{fig:fig1}. Graphene is an ideal material for studying electron hydrodynamics because it has a long $\lmr\sim1.0\um$~\cite{wang2013one} that significantly exceeds $\lee\sim0.2\um$~\cite{krishnakumar2017, berdyugin2019, kim2020control} at room temperature.  The width $w=0.3\unit{\um}$ of the constriction, which represents the characteristic length $\Lc$, is chosen similar to $\Dv\approx 0.2\unit{\um}$~\cite{palm2024}.
For this geometry, the experimental hallmark of nonlinear hydrodynamics is a transition from a reciprocal (Fig.~\ref{fig:fig1}\textbf{c}) to a non-reciprocal (Fig.~\ref{fig:fig1}\textbf{d}) flow with increasing flow velocities, including the appearance of vortices and jetting at the outlet of the constriction.  

We image currents in the graphene constriction by mapping their associated Oersted fields with a scanning NV magnetometer (Fig.~\ref{fig:fig1} and Methods). Fig.~\ref{fig:fig2}\textbf{a,b} presents measurements of the out-of-plane component of the Oersted field $\BzPM$, recorded for both upward ($+$) and downward ($-$) current.  Measurements are performed in the electron-doped regime at zero bias magnetic field.  The corresponding current densities $\JmPM$, obtained using inverse propagation of the Biot-Savart law (Methods), are shown in Fig.~\ref{fig:fig2}\textbf{c,d}.  

To isolate the non-reciprocal contribution to the transport, we calculate the difference between distributions of upward and downward current,
\begin{align}
	\jmNR &= \JmP/\IP - \JmM/\IM,
\end{align}
and likewise $\bzNR = \BzP/\IP + \BzM/\IM$ for the stray field, where normalization by the current amplitude $I^{(\pm)}$ accounts for variations in the device resistance caused by self-gating (Fig.~S1).
Fig.~\ref{fig:fig2}\textbf{e,f} presents the resulting $\bzNR$ and $\jmNR$ maps. Both patterns are antisymmetric about the midline (the dash-dotted line in Fig.~\ref{fig:fig2}\textbf{e}) and show prominent features near the inlet and outlet of the constriction, consistent with non-reciprocal transport (Fig.~\ref{fig:fig1}\textbf{d}). %
The experimental data are well reproduced by finite element simulations of the nonlinear hydrodynamic model (Fig.~\ref{fig:fig2}\textbf{g,h}, Fig.~S2 and Methods). 
A control measurement on a graphite device with the same geometry~\cite{supplementary} shows no indications of non-reciprocity, as expected (Fig.~\ref{fig:fig2}\textbf{i,j}).
Reference measurements with an exchanged source-drain configuration (Fig.~S3) further rule out self-gating~\cite{supplementary}.
Together, these observations provide clear evidence of the nonlinear hydrodynamic electron flow through the graphene constriction.

\subsection*{Convective acceleration of electron and hole fluids}

A key feature of the $(\uV\cdot\bm{\nabla})\uV$ term is its quadratic dependence on the drift velocity $u$. In Fig.~\ref{fig:fig3}\textbf{a-b}, we test this feature by recording stray field images as a function of applied current. To quantify the non-reciprocal contribution, we integrate the stray field maps over the inlet and outlet regions (squares in Fig.~\ref{fig:fig3}\textbf{a}) and plot their magnitude, termed the non-reciprocal flow strength $\SNR$ (Methods), as a function of the drift velocity $u/\vF$ (Fig.~\ref{fig:fig3}\textbf{c}). The result confirms the quadratic dependence $\SNR\propto u^2$ and is well reproduced by the finite element simulation (dashed curve in Fig.~\ref{fig:fig3}\textbf{c}).  The estimated Reynolds numbers at the largest drift velocity of $u\approx0.14\vF$ are $\Rev\approx1.4$ and $\Remr\approx0.5$.

The above experiments are performed in the electron-doped regime. In Fig.~\ref{fig:fig3}\textbf{d-f}, we show the corresponding measurements for hole doping. We find qualitatively similar field maps as for the electron-doped regime including the quadratic dependence of $\SNR$ on the drift velocity $u$. Crucially, however, the sign of the stray field is reversed.  
This sign reversal originates from a characteristic property of the convective acceleration term; it is the only term that inverts its sign when changing the carrier type ($q\rightarrow -q$) at zero magnetic field (Methods).  
This feature suggests an alternative method to determine the sign of charge carriers that, complementary to conventional Hall voltage measurements, does not require an external magnetic field. Fig.~\ref{fig:fig3}\textbf{g} completes the picture by plotting $\SNR$ as a function of carrier density. As expected, $\SNR$ changes from negative in the hole-doped regime to positive in the electron-doped regime and is close to zero around charge neutrality.

\subsection*{Nonlinear magnetotransport}

Finally, we investigate nonlinear hydrodynamic transport in a perpendicular magnetic field $\Bext\zv$. Fig.~\ref{fig:fig4} shows $\bzNR$ maps for both electrons (panels \textbf{a-b}) and holes (panels \textbf{c-d}) in a bias field $\Bext=\pm 0.2\unit{T}$. Compared to the measurements performed at zero field, the $\bzNR$ maps at $\Bext=\pm 0.2\unit{T}$ develop a pronounced asymmetry. The asymmetry is also visible in the associated current density patterns (Fig.~\ref{fig:fig4}\textbf{e-h}), and it is more pronounced for electron compared to hole carriers.  

Although a current deflection could be naively expected from the Lorentz force law, its presence in Fig.~\ref{fig:fig4} is intriguing because both magnetic terms in equation \eqref{eqn:nonlinear hydro u} -- the Lorentz deflection $\uV\times\zv$ and the Hall viscosity $\bm{\nabla}^2(\uV\times\zv)$\,~\cite{berdyugin2019,narozhny2022hydrodynamic,estrada2024alternative} -- are linear in the velocity $\uV$ and thus cannot affect the non-reciprocal flow.
Modeled on the convective acceleration~\cite{supplementary}, we therefore introduce the convective deflection
\begin{equation}\label{eqn:nonlinear e hydro bNL term}
	\bNL\wc\tmr(\uV\cdot\bm{\nabla})(\uV\times\zv)  
\end{equation}
where $(\uV\cdot\bm{\nabla})$ and $(\uV\times\zv)$ correspond to the nonlinear convection and the magnetic deflection, respectively, and $\bNL$ is a unitless prefactor. In analogy with the Hall viscosity, the new magnetic term can be regarded as the Hall convection.  Including the Hall convection term in our simulation with $\bNL$ as a fitting parameter~\cite{supplementary} we find excellent agreement with the measurements (Fig.~\ref{fig:fig4}\textbf{i-l}).

Notably, the Hall convection term does not appear in existing theories of classical hydrodynamics and magnetohydrodynamics~\cite{davidson2017}.  Its effect is further illustrated in the streamline plots of Fig.~\ref{fig:fig4}\textbf{m,n}. With the application of a magnetic field, the streamlines become deflected near the inlet and outlet of the constriction. The direction of the deflection depends on the sign of $q\Bext$. In addition, the two vortices at the outlet become different in size: the vortex co-rotating with the cyclotron motion expands, whereas the counter-rotating vortex shrinks. Correspondingly, the stray field measured above the larger vortex is enhanced, which qualitatively explains the observed asymmetry in the $\bzNR$ maps.  Further experiments will be needed to quantify the strength of the Hall convection term, $\bNL$, as a function of experimental parameters such as the carrier density, and to explain the stronger deflection of electrons compared to holes observed in the experiment (Fig.~\ref{fig:fig4}\textbf{a-d} and Fig.~S9).

\subsection*{Discussion and Outlook}

Our work establishes spatial imaging of currents as a powerful approach to investigating fluid dynamics in condensed matter systems. Graphene is a well-suited platform for such studies because it combines strong electron-electron interactions with weak momentum relaxation~\cite{polini2020viscous} and supports high current densities~\cite{berdyugin2022out}, all of which are essential for reaching the nonlinear hydrodynamic regime.
An exciting prospect following our work is to investigate electron fluids at even higher Reynolds numbers where pre-turbulence and turbulence set in~\cite{mendoza2011,gabbana2018,di2020turbulent}.  Their hallmark would be an increase in magnetic noise that could be probed using spin relaxometry~\cite{kolkowitz2015,rovny2024nanoscale,li2026multimodal}. Higher Reynolds numbers can be reached by increasing the $\lmr/\lee$ ratio and applying larger currents. 
For a drift velocity close to the Fermi velocity ($u\lesssim\vF$), $\lmr$ near the phonon-scattering limit~\cite{wang2013one} and optimized carrier density, $\Rev\approx\Remr\sim 10$ at room temperature. This value could possibly be increased to $\sim 20$ by working at cryogenic temperatures to reduce phonon scattering while simultaneously photo-exciting the electron gas~\cite{kravtsov2025viscous} to keep $\lee$ short. 
Whether such high Reynolds number can be reached in practice remains to be explored, as critical-current behavior~\cite{berdyugin2022out}, electron-phonon interactions~\cite{andersen2019}, current-induced heating and contact resistances could limit the parameter space.
A second prospect is a deeper investigation of the coupling between nonlinear charged fluids and external magnetic fields~\cite{polini2020viscous}. Graphene serves as a unique platform because it hosts charged fluids formed by carriers with opposite polarities~\cite{ku2020, ding2026direct}.  Understanding these hydrodynamic phenomena may facilitate device engineering for electrical characterization of nonlinear charged fluids and with prospective applications as rectifiers and terahertz detectors~\cite{geurs2020, kravtsov2025viscous}.

\section*{Methods}

\subsection*{Device fabrication}

Graphene and graphite devices were assembled from mechanically exfoliated flakes (monolayer graphene and hexagonal boron nitride (hBN)) using a dry transfer technique~\cite{wang2013one}. The graphene was encapsulated with a top hBN ($\sim7\unit{nm}$) and a bottom hBN ($\sim25\unit{nm}$), while the graphite ($\sim4\unit{nm}$) was only covered by a top hBN ($\sim6\unit{nm}$). 
We defined the pattern of electrical contacts using e-beam lithography, removed the area unprotected by the lithography mask with reactive ion etching ($\mr{CHF_3/O_2}$ plasma), and subsequently deposited Cr/Au ($10/40~\mr{nm}$) through an e-beam evaporator followed by lift-off to create one-dimensional contacts~\cite{wang2013one}. Using a second e-beam lithography step followed by etching, we patterned the designed geometry. The device featured a wide channel (width $W=2\unit{\mu m}$) with a length of $6.5\unit{\mu m}$ and a narrow channel (width $w=0.3\unit{\mu m}$) in the center with a length of $1.5\unit{\mu m}$. Optical microscope images of the devices are shown in Fig.~S1. 

The graphene device was equipped with a graphite back-gate to tune the carrier density via a back-gate voltage $\Vbg$. According to a capacitance model including the average self-gating effect induced by a source-drain bias voltage $\Vsd$,
\begin{align}
	\bar{n}(\Vbg,\VbgCNP,\Vsd)\approx\frac{\varepsilon_0\varepsilon^\mr{hBN}_r}{ed^\mr{hBN}_\mr{bot}}(\Vbg-\VbgCNP-0.5\Vsd)  \notag \\
	\approx 0.83\times10^{12}~\mr{V}^{-1}\mr{cm}^{-2}\cdot (\Vbg-\VbgCNP-0.5\Vsd)~. \label{eqn: n vs Vbg}
\end{align}
Here, $\bar{n}$ is the carrier density spatially-averaged over the device and positive (negative) value corresponds to electrons (holes) as the majority carriers, $\varepsilon^\mr{hBN}_r\approx3.76$, $d^\mr{hBN}_\mr{bot}\approx25~\unit{nm}$, and $\VbgCNP$ corresponds to the $\Vbg$ at the charge neutrality point where the resistance reaches maximum at $\Vsd\approx0$.  In our experiments, $\VbgCNP\approx-0.24\unit{V}$ (Fig.~S1). 
We use $n=\bar{n}(\Vbg,\VbgCNP,\Vsd=0)$ to denote the carrier density induced by the back-gate.
Applying $|\Vbg|\lesssim1\unit{V}$ corresponds to a carrier density $|n|\lesssim1\nUnit$.  

\subsection*{Scanning magnetometer setup}
Experiments were carried out on the room-temperature scanning nitrogen-vacancy (NV) magnetometer setup described in Refs.~\cite{palm2024, ding2026direct}.  We used diamond scanning probes (QZabre Ltd.) fabricated from a (111)-oriented diamond crystal whose NV centers have an out-of-plane anisotropy axis, which is important to work in out-of-plane magnetic fields.  The diamond probe was attached to a quartz tuning fork with constant amplitude feedback for tip-sample distance control.
Optical initialization and readout of the NV spin was achieved with a $520~\mr{nm}$ pulsed diode laser and a single-photon counting module (Excelitas SPCM-AQRH). Control of the NV spin state was performed by passing microwave pulses through an aluminum bond wire positioned in close proximity ($\sim30~\mr{\mu m}$) to the tip. Microwave pulses were generated by upconverting the signals from an arbitrary waveform generator (Spectrum DN2.663-04) and a local oscillator (QuickSyn FSW-0020) with an IQ mixer (MMIQ-0218L). The out-of-plane bias magnetic field was generated by permanent magnets located beneath the sample stage.

To control $\Vsd$ and $\Vbg$ during magnetometry measurements, we used additional channels of the same arbitrary waveform generator that generates microwave signals.  We further monitored the induced current in the device via a transimpedance amplifier (FEMTO DHPCA-100) and the data acquisition module of a lock-in amplifier (Zurich instruments MFLI). We recorded a current trace at each pixel of a magnetometry scan to later extract the current magnitudes $I^{(\pm)}$ for $\Vsd^{(\pm)}$, and compute their mean $I=(I^{(+)}+I^{(-)})/2$. All values of $I$ reported in the main text correspond to the average over all pixels of the scan. In our experiments, we used $\Vsd$ of up to $\sim200\unit{mV}$, resulting in $I$ up to $\sim60\uA$.

\subsection*{Quantum imaging protocol}
We detected the current-generated stray field using an AC quantum sensing technique~\cite{ku2020, vool2021, palm2022,palm2024, ding2026direct}.  In brief, we prepare the NV spin in a superposition state using a $\pi/2$ microwave pulse, let it evolve for a duration $\tau\sim10\us$, and detect its final state by optical readout after a second $\pi/2$ microwave pulse.  We then use phase cycling~\cite{palm2022} of the second $\pi/2$ microwave pulse to extract the quantum phase $\phi$, which is related to the stray magnetic field by
\begin{equation}
	\phi = \gamma\int_{0}^{\tau}B_z(t)g(t)\mr{d}t \ ,
\end{equation}
where $\gamma=28\unit{GHz/T}$ is the gyromagnetic ratio of the NV spin and $g(t)$ is the modulation function of the sensing protocol.  Note that the NV center we use in this work is mostly sensitive to the $B_z$ projection of the magnetic field because of its out-of-plane orientation.

For every pixel of a magnetometry scan, we record $\BzPM$ for both source-drain polarities $\Vsd^{(\pm)}$.  Together with the extracted current amplitudes $\IPM$, we obtained normalized Oersted field maps $\bzPM = \BzPM/\IPM$. The normalization is relevant for calculating the non-reciprocal maps, \eg, $\bzNR=\bzP+\bzM$. Since the sum of two maps does not cancel a constant background offset, which can arise from systematic pulse errors, we calculate the average of $\bzNR$ outside the device region and subtract this value from the $\bzNR$ map.

We note that throughout the manuscript, lowercase variables (\eg, $\bzPM$) denote normalized magnetic fields by the total current with units of T/A, while uppercase variables (\eg, $\BzPM$) denote direct magnetic field values with units of $\uT$. 

\subsection*{Current density reconstruction}
To reconstruct a current density map from the measured stray field map, we used reverse propagation of Biot-Savart law~\cite{roth1989,chang2017}, which in the Fourier space reads: 
\begin{align}\label{eqn:bs-law in k-space}
	\hat{b}_x &= \frac{\mu_0}{2}e^{-kz}\hat{j}_y \\
	\hat{b}_y &= -\frac{\mu_0}{2}e^{-kz}\hat{j}_x 
\end{align}
Here, hat symbols denote 2D Fourier transformation in the image plane, $k=\sqrt{k^2_x+k^2_y}$ with $(k_x,k_y)$ being the reciprocal space vector, $\mu_0=4\pi\times10^{-7}~\mr{T\cdot m/A}$, $z$ denotes the sensor-sample standoff distance, and $(\hat{j}_x,\hat{j}_y)$ denotes the current density vector in the Fourier space.
Based on the equations above, we could define two-dimensional current density
\begin{align}
	j_x &= -\frac{2}{\mu_0}b_y \\
	j_y &= \frac{2}{\mu_0}b_x
\end{align}
which inherit the low-pass filtering of the stray magnetic field maps, with a filter function $e^{-kz}$ in the Fourier space. Accordingly, the current magnitude is given by $j = \sqrt{j_x^2 + j_y^2}$. The magnetic field components $b_x$ and $b_y$ were obtained from $b_z$ in the Fourier-space~\cite{roth1989,lima2009}:
\begin{align}
	\hat{b}_x &= -ik_x \hat{b}_z/k \\
	\hat{b}_y &= -ik_y \hat{b}_z/k
\end{align}
%

\subsection*{Non-reciprocal flow strength $\SNR$}

To quantify the nonlinear contribution to transport, we define the non-reciprocal flow strength
\begin{equation}
	\SNR=\frac{K_\mr{TR}+K_\mr{BL}-K_\mr{TL}-K_\mr{BR}}{4}~,
\end{equation}
where $K_\mr{P}=\sum_{i\in\mr{P}}(\BzNR)_i\Delta_A$ is the sum over pixels in the $1\um\times1\um$ squares marked in Fig.~\ref{fig:fig3}\textbf{a}, where $\mr{P}\in$\{TL(top left), TR (top right), BL (bottom left), BR (bottom right)\}, and $\Delta_A$ is the size of a pixel in $\um^2$. The unit of $\SNR$ is $\uT\times\um^2$.
The uncertainty of $\SNR$ (vertical error bar in Fig.~\ref{fig:fig3}\textbf{c,f,g}) is obtained using error propagation,
\begin{equation}
	\sigma_{\SNR}=\frac{1}{4}\sqrt{\sum_{\mr{P}}\sigma^2_{\bzNRint}} \ ,
\end{equation}
with
\begin{equation}
	\sigma_{\bzNRint}=\Delta_A\sqrt{\sum_{i\in\mr{P}}\sigma^2_{\BzNR}}=\sigma_{\BzNR}\Delta_A\sqrt{N_\mr{P}} \ .
\end{equation}
Here, $\sigma_{\BzNR}$ is the background noise obtained by computing the standard deviation of $\BzNR$ from a region outside the device that has zero signal. $N_\mr{P}$ denotes the number of pixels in square P.

\subsection*{Macroscopic model of semiclassical magnetotransport}

To describe the semiclassical magnetotransport in the single-carrier regime, we use a macroscopic model from the Navier-Stokes-Ohm equation (equation \eqref{eqn:nonlinear hydro u}) with the Hall convection term (equation \eqref{eqn:nonlinear e hydro bNL term}):

\begin{widetext}
\begin{equation}\label{eqn:nonlinear e hydro -J}
	-\sigma\nabla\Phi = (1-\Dv^2\nabla^2+\fNL\J\cdot\nabla)\J
	+\mu\Bext(1+\Dh^2\nabla^2+\bNL\fNL\J\cdot\nabla)(\J\times\zv)
	\ ,
\end{equation}
\end{widetext}
where $\bm{\mathrm{J}}$ denotes the two-dimensional current density satisfying the continuity equation:
\begin{equation}\label{eqn:continuity equation}
	\bm{\nabla}\cdot\bm{\mr{J}}=0 \ .
\end{equation}
Here, $\Phi$ is the electrical potential, $\sigma=|n|q^2\tmr/\mast$ is the Drude conductivity, $\Dv=\sqrt{\nu\tmr}$ is the Gurzhi length, $\fNL=\tmr/(|n|q)$ is the nonlinear coefficient, 
$\mu=-q\tmr/\mast$ is the mobility, $\Dh=\sqrt{\nuH/\wc}$ is the diffusion length associated with the Hall viscosity, $\wc = -q\Bext/\mast$ is the cyclotron frequency, and $\bNL$ is the unitless prefactor linked to the strength of the Hall convection.  $m^\star=\hbar\kF/\vF$ is the cyclotron mass, where $\kF$ and $\vF$ denote the Fermi wave vector and Fermi velocity, respectively. For monolayer graphene, $\vF\approx10^6~\unit{m/s}$.
Further details about the model are given in~\cite{supplementary}.

We note that $\sigma$, $\Dv$, $\Dh$ and $\beta$ are always positive regardless of the sign of charge carries $q$; by contrast, $\fNL$ and $\mu$ are positive or negative depending on the sign of $q$.
At zero magnetic field, the convective acceleration term $\fNL(\J\cdot\nabla)\J$ therefore is the only term that reverses its sign when changing the carrier type ($q\rightarrow -q$), serving as an experimental hallmark for nonlinear hydrodynamic transport.
As shown in Fig.~\ref{fig:fig3}, electron and hole carriers indeed lead to opposite directions of non-reciprocal current flow and accordingly opposite signs of the stray field maps, corroborating our conclusion.

\subsection*{Finite element simulation of current distribution}

The two-dimensional current distributions were simulated with finite element methods using COMSOL Multiphysics~\cite{aharon2022,palm2024,ding2026direct}.
The partial differential equations were set by equations~\eqref{eqn:nonlinear e hydro -J} and \eqref{eqn:continuity equation}. All its coefficients were expressed as a function of four input parameters, namely the Fermi energy $\EF$ (determined by the carrier density $n$), the electron-electron scattering length $\lee$, the carrier mobility $\mu$, and the Hall convection factor $\bNL$.  
We imposed Dirichlet boundary conditions at source and drain contacts. Additionally, we set no-slip boundary conditions for the remaining boundaries of graphene. 
Further details about the simulation are given in~\cite{supplementary}. 

\subsection*{Experimental parameters for figures 2-4}
\begin{figure*}[h]
	\centering
	\includegraphics[width=\textwidth]{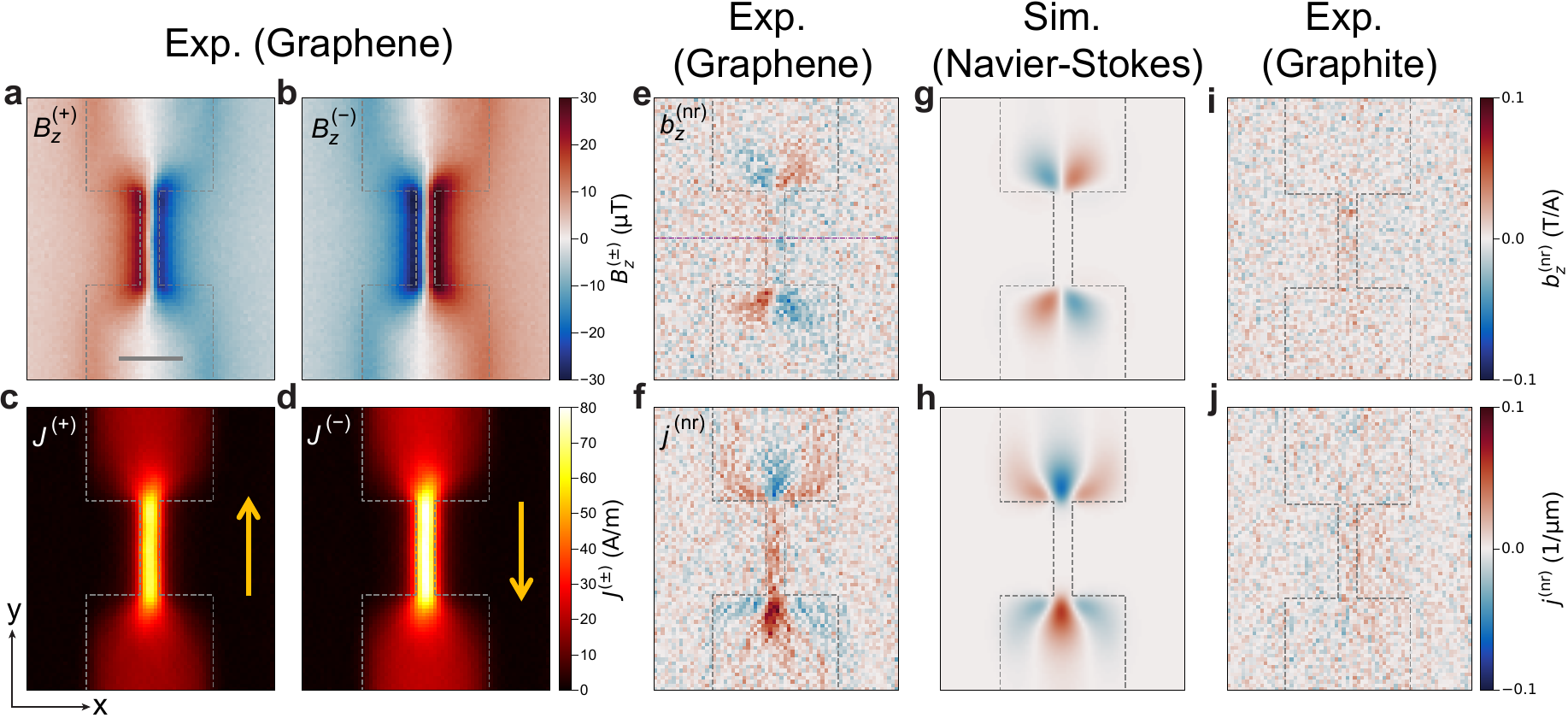} 
	\caption{
		{\bf Observation of non-reciprocal current flow.}
		{\bf a-d,} Measured out-of-plane component of the Oersted field $\BzPM$({\bf a,b}) and corresponding current distribution $\JmPM$({\bf c,d}) in the graphene device with electron doping ($n\approx0.53\nUnit$). The current magnitudes are $\IP\approx 34\uA$ and $\IM\approx 42\uA$.
		Gray dashed lines indicate the graphene boundaries.
		Scale bar, $1\unit{\um}$.
		{\bf e,} Non-reciprocal component of the Oersted field $\bzNR$ in the graphene device, obtained by adding {\bf a} and {\bf b} normalized by the corresponding current magnitudes $\IPM$.
		{\bf f,} Associated non-reciprocal current distribution $\jmNR$, obtained by taking the difference between {\bf c} and {\bf d} normalized by the corresponding current magnitudes $\IPM$. 
		{\bf g-h,} Finite element simulation of $\bzNR$ and $\jmNR$ maps using the Navier-Stokes-Ohm equation.
		{\bf i-j,} Measured $\bzNR$ and $\jmNR$ maps of a graphite control device with the same geometry. The current magnitudes are $\IP\approx\IM\approx 45\uA$.
	}
	\label{fig:fig2}
\end{figure*}

Fig.~\ref{fig:fig2}{\bf a-f} present the measurement at $\Vbg=0.4\unit{V}$ ($n\approx0.53\nUnit$) and $\Vsd^{(\pm)}=\pm160\unit{mV}$ with $\{\IP,\IM\}\approx\{34, 42\}\unit{\uA}$.  
Fig.~\ref{fig:fig2}{\bf i-j} present the (graphite) measurement at $\Vsd^{(\pm)}=\pm340\unit{mV}$ with $\{\IP,\IM\}\approx\{45, 45\}\unit{\uA}$. 
The simulations in Fig.~\ref{fig:fig2}{\bf g-h} use parameters $\lee=0.12\um$, $\lmr=1.1\um$. 

\begin{figure*}[h]
	\centering
	\includegraphics[width=\textwidth]{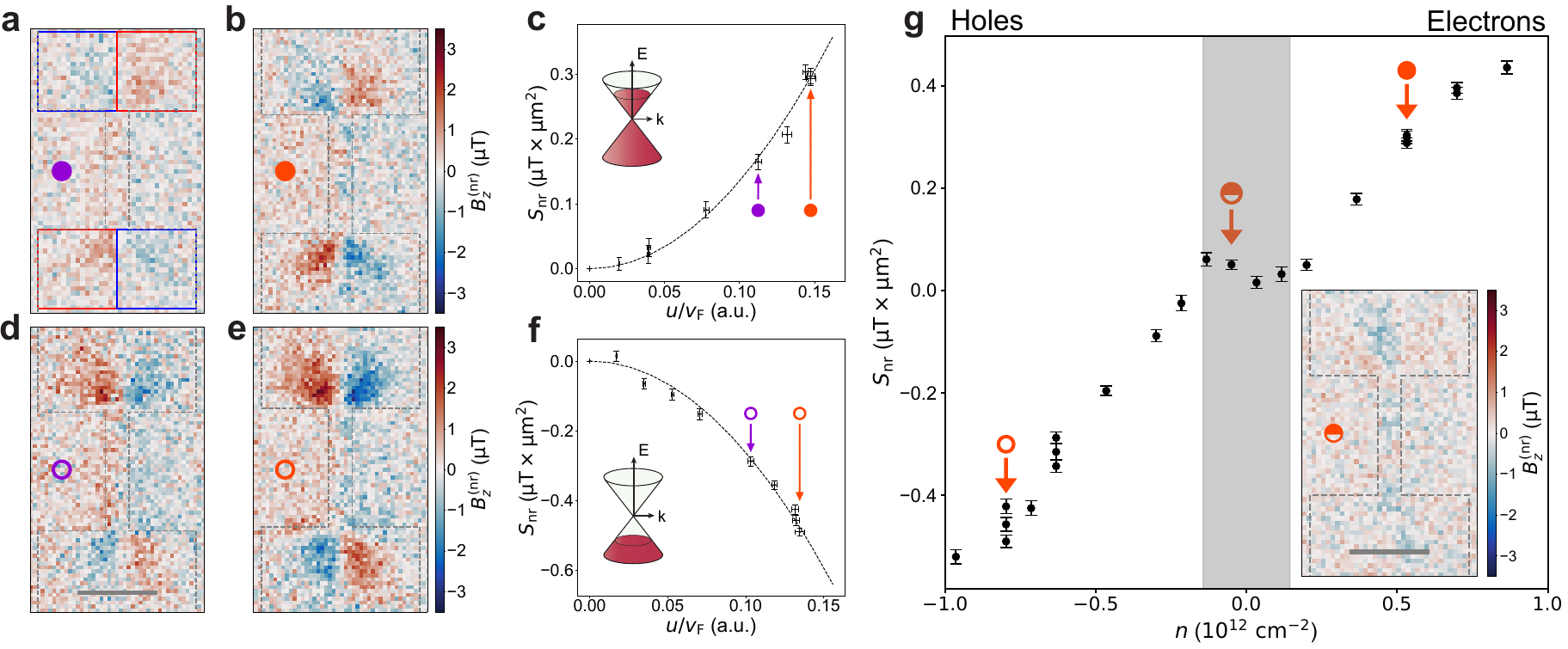}
	\caption{
		{\bf Nonlinear transport for electrons and holes.}
		{\bf a-c,} Electron fluids. Measured $\BzNR=I\bzNR$ images at an averaged drift velocity $u=I/(wne)\approx0.11\vF$({\bf a}) and $0.14\vF$({\bf b}), where $\vF$ is the Fermi velocity and $I=(\IP+\IM)/2$. Red and blue squares in {\bf a} identify $1\um\times1\um$ regions near the inlet and outlet of the constriction used to calculate the strength of the non-reciprocal flow, $\SNR$ (Methods).
		{\bf c,} Non-reciprocal flow strength, $\SNR$, plotted as a function of $u/\vF$.  Dots represent the experimental data and the curve represents the Navier-Stokes-Ohm simulation. Purple and orange circles correspond to the measurements in {\bf a} and {\bf b}, respectively. 
		{\bf d-f,} Corresponding measurements and simulation for hole fluids, where $u\approx0.1\vF$({\bf d}) and $0.13\vF$({\bf e}).
		{\bf g,} Carrier doping dependence of $\SNR$. Filled, half-filled and unfilled orange circles correspond to the measurements in {\bf b}, the inset and {\bf f} representing the electron-doped, two-carrier and hole-doped regimes, respectively. The inset shows the $\BzNR$ map measured around charge neutrality (grey region) where no clear non-reciprocal pattern emerges.
		Error bars in {\bf c}, {\bf f} and {\bf g} are one standard deviation (Methods).
		Scale bars, $1\um$.
	}
	\label{fig:fig3}
\end{figure*}

Fig.~\ref{fig:fig3}{\bf a-c} present the measurements at $\Vbg=0.4\unit{V}$ ($n\approx0.53\nUnit$). Fig.~\ref{fig:fig3}{\bf a} is imaged at $\Vsd^{(\pm)}=\pm120\unit{mV}$ with $\{\IP,\IM\}\approx\{27, 31\}\unit{\uA}$. Fig.~\ref{fig:fig3}{\bf b} is imaged at $\Vsd^{(\pm)}=\pm160\unit{mV}$ with $\{\IP,\IM\}\approx\{33, 41\}\unit{\uA}$. Fig.~\ref{fig:fig3}{\bf c} contains measurements at $|\Vsd|\in[20, 160]\unit{mV}$ ($I\in[4, 42]\uA$). 
The simulations in Fig.~\ref{fig:fig3}{\bf c} use parameters $\lee=0.12\um$, $\lmr=1.1\um$. 

Fig.~\ref{fig:fig3}{\bf d-f} present the measurements at $\Vbg=-1.2\unit{V}$ ($n\approx-0.80\nUnit$). Fig.~\ref{fig:fig3}{\bf d} is imaged at $\Vsd^{(\pm)}=\pm120\unit{mV}$ with $\{\IP,\IM\}\approx\{41, 38\}\unit{\uA}$. Fig.~\ref{fig:fig3}{\bf e} is imaged at $\Vsd^{(\pm)}=\pm160\unit{mV}$ with $\{\IP,\IM\}\approx\{54, 49\}\unit{\uA}$. Fig.~\ref{fig:fig3}{\bf f} contains measurements at $|\Vsd|\in[20, 160]\unit{mV}$ ($I\in[6, 54]\uA$). 
The simulations in Fig.~\ref{fig:fig3}{\bf f} use parameters $\lee=0.10\um$, $\lmr=1.4\um$. 

Fig.~\ref{fig:fig3}{\bf g} presents the measurements at $\Vbg\in[-1.4\unit{V},0.8\unit{V}]$ ($n\in[-1,1]\nUnit$) and $\Vsd^{(\pm)}=\pm160\unit{mV}$ ($I\in[9, 60]\uA$). The inset of Fig.~\ref{fig:fig3}{\bf g} is imaged with $\Vbg=-0.3\unit{V}$ ($n\approx-0.05\nUnit$) and $\{\IP,\IM\}\approx\{11, 9\}\unit{\uA}$.

\begin{figure*}[h]
	\centering
	\includegraphics[width=0.65\textwidth]{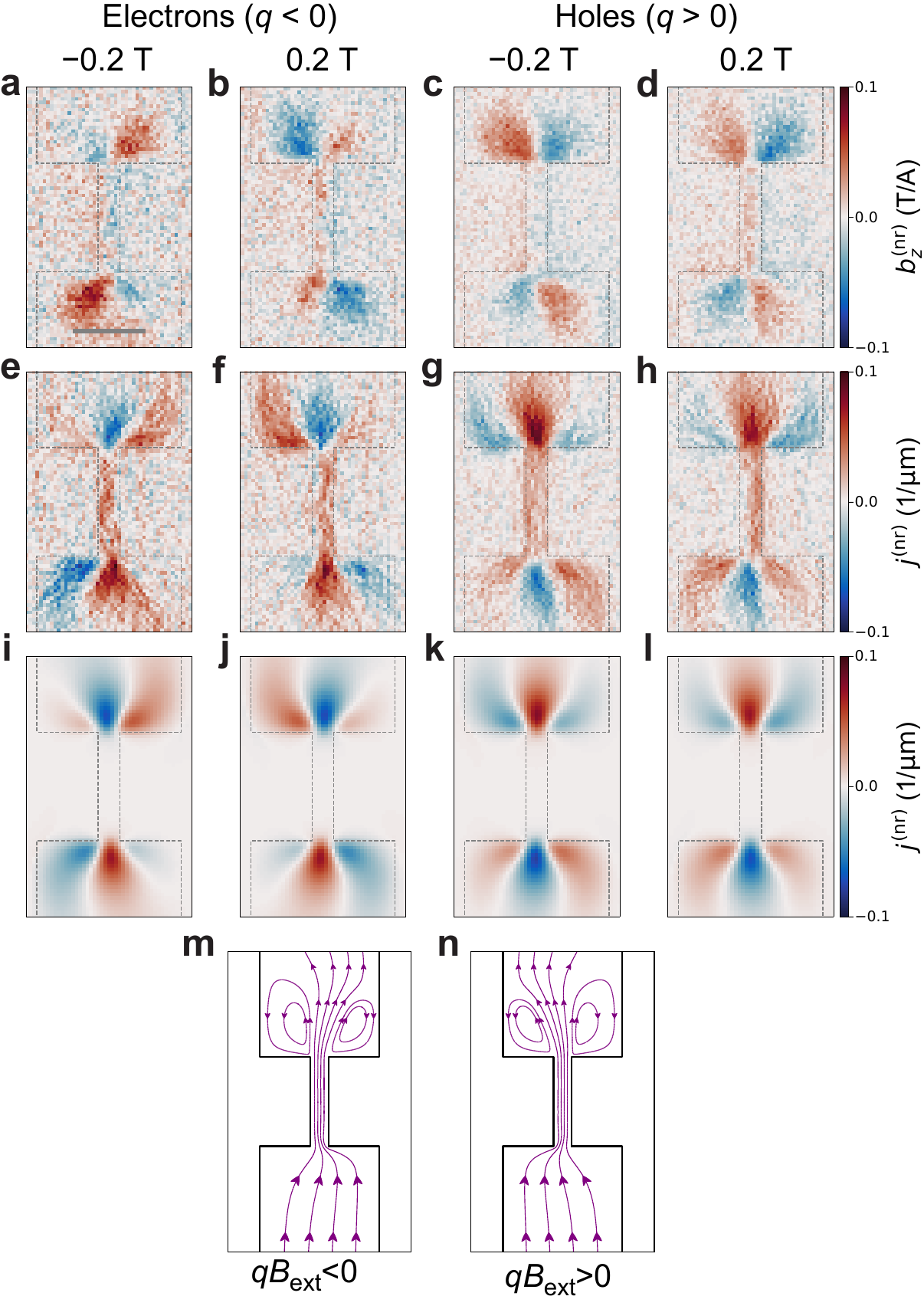} 
	\caption{
		{\bf Hall convection emerging in a perpendicular magnetic field.}
		{\bf a-b}({\bf c-d}){\bf,} Measured $\bzNR$ maps for electron (hole) fluids at $\Bext=\pm 0.2\unit{T}$.  Scale bar, $1\unit{\um}$.  
		{\bf e-h,} Associated $\jmNR$ maps.
		{\bf i-l,} Simulated $\jmNR$ maps including the Hall convection term, equation~\eqref{eqn:nonlinear e hydro bNL term}.
		{\bf m-n,} Flow profiles in a magnetic field: the streamlines become deflected near the inlet and outlet of the constriction, and the vortices expand or shrink depending on whether they are co-rotating or counter-rotating with the cyclotron motion.
	}
	\label{fig:fig4}
\end{figure*}

Fig.~\ref{fig:fig4} presents measurements at $\Vsd^{(\pm)}=\pm160\unit{mV}$.
Fig.~\ref{fig:fig4}{\bf a-b} are imaged at $\Vbg=0.6\unit{V}$ ($n\approx0.70\cdot10^{12}~\mr{cm^{-2}}$) with $\{\IP,\IM\}\approx\{39, 46\}\unit{\uA}$ and $\{42, 48\}\unit{\uA}$, respectively.
Fig.~\ref{fig:fig4}{\bf c-d} are imaged at $\Vbg=-1.4\unit{V}$ ($n\approx-0.96\cdot10^{12}~\mr{cm^{-2}}$) with $\{\IP,\IM\}\approx\{60, 57\}\unit{\uA}$ and $\{59, 55\}\unit{\uA}$, respectively.
Fig.~\ref{fig:fig4}{\bf i}({\bf j}) presents the simulation with $\lee=0.12\um$, $\lmr=1.3\um$, and $\bNL=0.074(0.064)$. 
Fig.~\ref{fig:fig4}{\bf k}({\bf l}) presents the simulation with $\lee=0.10\um$, $\lmr=1.6\um$, and $\bNL=0.024(0.019)$. 

All measurements were acquired with the same scanning probe ($\theta\approx3.5\degree$ and $\varphi\approx135\degree$).
The standoff distance $z$ in the simulation corresponds to the best estimate from the corresponding measurements~(Fig.~S7). For Fig.~\ref{fig:fig2}{\bf g-h}, we use $z=125\unit{nm}$. For Fig.~\ref{fig:fig3}{\bf c}, we use $z=120\unit{nm}$ (the average of the estimated $z$ for measurements in Fig.~\ref{fig:fig3}{\bf c}). For Fig.~\ref{fig:fig3}{\bf f}, we use $z=110\unit{nm}$ (the average of the estimated $z$ for measurements in Fig.~\ref{fig:fig3}{\bf f}). For Fig.~\ref{fig:fig4}{\bf i-l}, we use $z=\{105,110,110,115\}\unit{nm}$.


\bibliographystyle{naturemag}
\bibliography{library}

{\bf Data availability:} 
The data that support the findings of this study are available from the corresponding author upon reasonable request.

{\bf Acknowledgments:}
The authors thank J. Rhensius and the staff of the ETH cleanroom facility FIRST for support in nanofabrication; the Ensslin group for access to their graphene infrastructure;  K. Ensslin, D. Bandurin, A.F.Young for helpful discussions; Ensslin Group members, especially L. Osterag, C. Adam, C. Agero, A. Denisov, A. Mestre-Tora, M. Niese, M. Perego and M. Ruckriegel for input on stack fabrication; W. Huang for providing a device related to the project in the initial phase; B. Zybach for building the switching box used in the experimental setup; A. Mechnich for help on characterizing diamond probes; S. Guerrero, N. Meinhardt for input on experimental setup; and N. Gross, R. Peng and J. Smet for sharing related work. J.E. would also like to acknowledge R. Brito, E. Díaz and F. Domínguez-Adame.

{\bf Funding:} 
We acknowledge support from the European Research Council through ERC CoG 817720 (IMAGINE) and the Swiss National Science Foundation through Project Grant 200020\_212051.  K.W. and T.T. acknowledge support from the JSPS KAKENHI (Grant Numbers 21H05233 and 23H02052) , the CREST (JPMJCR24A5), JST and World Premier International Research Center Initiative (WPI), MEXT, Japan. J.E. acknowledges funding from "Ministerio de Ciencia, Innovación y Universidades (PID2022-136285NB-C31 and PID2025-167704NB-C21)". S.K. acknowledges funding from the European Union's Horizon Europe research and innovation programme under the Marie Skłodowska-Curie grant agreement No 101267136 (TipTop).

{\bf Author contributions:}
C.D., J.E. and C.L.D. designed the experiment. T.T. and K.W. supplied the high-quality hBN material. C.D. fabricated the graphene and graphite devices. M.K. contributed to the graphene stack. C.D. carried out the experiments and performed the simulation. C.D. analyzed the data with inputs from J.E., S.K., M.K. and C.L.D.. D.S. contributed at the beginning of the project. C.D. and C.L.D. wrote the manuscript with inputs from J.E. and S.K.. All authors discussed the results.

{\bf Competing interests:}
The authors declare no competing interests.

{\bf Materials \& Correspondence:} 
Correspondence and requests for materials should be addressed to C.D. (chding@phys.ethz.ch) and C.L.D. (degenc@ethz.ch).

\clearpage
\newpage

\newpage

\newpage

\newpage

\end{document}